\documentclass[trackchanges,twocolumn,twocolappendix]{aastex701}
\usepackage{ragged2e}

\shorttitle{\textit{Roman} SL model of ACTCL0330}
\shortauthors{L. J. Furtak et al.}
\begin{document}

%\title{Modeling the first \textit{Roman} strong lensing galaxy cluster ACT-CL~J0330-5227 with \textit{Roman} imaging and grism spectroscopy}
\title{A new era in strong gravitational lensing -- The first cluster lens model from \textit{Roman} imaging and spectroscopy}

\author[orcid=0000-0001-6278-032X]{Lukas J. Furtak}
\affiliation{Department of Astronomy, The University of Texas at Austin, Austin, TX 78712, USA}
\affiliation{Cosmic Frontier Center, The University of Texas at Austin, Austin, TX 78712, USA}
\email[show]{\url{furtak@utexas.edu}}

\author[orcid=0000-0002-5588-9156]{Vasily Kokorev}
\affiliation{Department of Astronomy, The University of Texas at Austin, Austin, TX 78712, USA}
\affiliation{Cosmic Frontier Center, The University of Texas at Austin, Austin, TX 78712, USA}
\email{vasily.kokorev.astro@gmail.com}

\author[orcid=0000-0002-5104-8245]{Pierluigi Rinaldi}
\affiliation{Department of Astronomy, The University of Texas at Austin, Austin, TX 78712, USA}
\affiliation{Cosmic Frontier Center, The University of Texas at Austin, Austin, TX 78712, USA}
\email{prinaldi@utexas.edu}

\author[orcid=0000-0002-0302-2577]{John Chisholm}
\affiliation{Department of Astronomy, The University of Texas at Austin, Austin, TX 78712, USA}
\affiliation{Cosmic Frontier Center, The University of Texas at Austin, Austin, TX 78712, USA}
\email{Chisholm@austin.utexas.edu}

\author[0000-0003-2718-8640]{Joseph F. V. Allingham}
\affiliation{Department of Physics, Ben-Gurion University of the Negev, P.O. Box 653, Be'er-Sheva 8410501, Israel}
\email{allingha@post.bgu.ac.il}

\author[orcid=0000-0002-0350-4488]{Adi Zitrin} 
\affiliation{Department of Physics, Ben-Gurion University of the Negev, P.O. Box 653, Be'er-Sheva 8410501, Israel}
\email{zitrin@bgu.ac.il}

\author[0000-0001-9411-3484]{Miriam Golubchik}
\affiliation{Department of Physics, Ben-Gurion University of the Negev, P.O. Box 653, Be'er-Sheva 8410501, Israel}
\email[]{golubmir@post.bgu.ac.il}

\author[0000-0001-8519-1130]{Steven L. Finkelstein}
\affiliation{Cosmic Frontier Center, The University of Texas at Austin, Austin, TX 78712, USA}
\affiliation{Department of Astronomy, The University of Texas at Austin, Austin, TX 78712, USA}
\email[]{stevenf@astro.as.utexas.edu}

\begin{abstract}
We present the first strong lensing (SL) mass model of a galaxy cluster constructed from \textit{Nancy Grace Roman Space Telescope} (\textit{Roman}) wide-field imaging and grism spectroscopy. The lens, ACT-CL~J0330-5227 (ACTCL0330; $z_{\mathrm{d}}=0.44$), lies behind the \textit{Roman} commissioning target Abell~3128 ($z=0.06$). Where ground-based observations identified a single arc, the \textit{Roman} imaging resolves 11 multiple images of three distinct background galaxies. The \textit{Roman} grism spectroscopy independently measures the redshift of the previously known arc at $z=1.454\pm0.004$. We show that the \textit{Roman} data enable an end-to-end SL model\footnote{We make our lens model and catalogs publicly available on \\ \texttt{Zenodo}: \dataset[doi:10.5281/zenodo.25246156]{https://doi.org/10.5281/zenodo.25246156}.} that reproduces the image positions with an RMS of $\Delta_{\mathrm{RMS}}=0.19''$. We measure an Einstein radius of $\theta_{\mathrm{E}}=7.9''\pm0.8''$ for a source at $z_{\mathrm{s}}=2$ ($\theta_{\mathrm{E}}=12''\pm1''$ at $z_{\mathrm{s}}=10$) and a total mass of $M(<200\,\mathrm{kpc}) = (1.2\pm0.2)\times10^{14}\,M_\odot$. Our results prove that \textit{Roman} imaging \textit{and} slitless spectroscopy are of sufficient quality to perform accurate SL mass modeling. We predict that the full \textit{Roman} footprint planned for the next five years will cover $\sim$370 massive galaxy clusters, meaning that \textit{Roman} will potentially uncover a total of area of $\sim$0.5\,deg$^2$ magnified $\mu>3$ for a source at $z_{\mathrm{s}}=10$. These planned wide-area surveys with \textit{Roman} therefore hold the potential to assemble an unparalleled sample of well-characterized SL systems, enabling systematic searches for intrinsically faint galaxies, quasars, multiply-imaged supernovae, and even individual stars out to the Cosmic Dawn.
\end{abstract}

\keywords{\uat{Strong gravitational lensing}{1643} --- \uat{Dark matter}{353} --- \uat{Galaxy clusters}{584} --- \uat{Abell clusters}{9}}


\section{Introduction} \label{sec:intro}
The very first observations of the \textit{Nancy Grace Roman Space Telescope} \citep[\textit{Roman};][]{spergel15,akeson19} were revealed to the press on December 7, 2026, and made publicly available for science on December 8. With its unprecedented field of view, \textit{Roman} will map large portions of the sky in optical and near-infrared (NIR) wavelengths to depths and spatial resolutions unattainable from the ground, matching those of the \textit{Hubble Space Telescope} (HST). It initiates a new era in astronomical observation where space-based resolution and depth is no longer limited to the small fields of view of the HST and the JWST.

One field of science for which space-based, or expensive 10\,m-telescope resolution is crucial is the strong gravitational lensing effect by massive galaxies and galaxy clusters. As the most massive gravitationally bound structures in the Universe, galaxy clusters are still forming at $z=0$ at nodes of the Cosmic Web \citep[e.g.][]{delapparent86} and thus not yet fully virialized. Strong lensing (SL) therefore represents the method of choice to constrain their mass distribution, which is dominated by invisible dark matter (DM), since it does not need to rely on assumptions of hydrostatic equilibrium \citep[e.g.][]{geller13}. Studying the DM content of massive galaxy clusters with SL mass modeling can therefore help to probe cosmology \citep[e.g.][]{donahue98,ebeling07,miller18,asencio21} and constrain the physics of large-scale structure formation \citep[e.g.][]{frye23}. Furthermore, thanks to the magnification and time-delays induced by SL into sources located behind a lensing cluster, SL clusters are extremely valuable as `cosmic telescopes' to study high-redshift sources that would otherwise be too faint to be observed \citep[e.g.][]{maizy10,monna14,livermore17,atek18,coe19,roberts-borsani23,williams23,kokorev26_venus}. For example, SL studies of high-redshift objects have enabled us to detect among the most distant galaxies known to date \citep[e.g.][]{nakane26,kokorev26_venus}, constrain the extreme faint-end of the ultra-violet (UV) luminosity function at high-redshifts and cosmic reionization \citep[e.g.][]{livermore17,atek18,atek24a,chemerynska26,jecmen26}, discover multiply-imaged `Little Red Dots' \citep[LRDs; e.g.][]{furtak24b,golubchik26,zhang25,yanagisawa26}, and even single stars out to high redshifts \citep[e.g.][]{kelly18,welch22a,welch22b,meena23a,furtak26}. Finally, the gravitational time-delays allow us to probe time-scales that would otherwise be unattainable on human time-scales and thus enable long-term monitoring of active galactic nucleus (AGN) and LRD variability at high redshifts \citep[e.g.][]{furtak23b,furtak25,golubchik24,zhang25}, and to use multiply-imaged supernovae (SNe) to constrain the Hubble constant $H_0$ \citep[e.g.][]{frye24,pascale24,coulter26,larison26}. Despite this enormous scientific potential of SL by galaxy clusters, the number of known and studied SL clusters is currently limited to $\sim100$ \citep[e.g.][]{richard10,zitrin15a,fox22,cerny26,oguri26,allingham26b}, mostly due to the fact that the high-resolution space-based observations with HST or JWST required to detect SL features, i.e.\ strongly magnified and distorted multiple images and arcs, are hard to obtain. Now, with \textit{Roman}, this will no longer be a bottleneck and we can expect numerous new SL clusters to be discovered in the coming years.

Among the very first fields observed by \textit{Roman} is the massive galaxy cluster Abell~3128 at $z=0.06$ \citep{abell89}. While Abell~3128 itself is too close to be an efficient gravitational lens, there is a second galaxy cluster in its background: ACT-CL J0330-5227 (ACTCL0330 hereafter) at $z_{\mathrm{d}}=0.4417\pm0.0008$ \citep{sifon13} was initially discovered by \citet{werner07} as a separate X-ray peak north-east of Abell~3128 and later confirmed by its Sunyaev–Zeldovich (SZ) effect \citep{sunyaev72} with the Atacama Cosmology Telescope \citep[ACT;][]{hincks10} and the South Pole Telescope \citep{bleem15}. The latest mass estimate from its SZ signal, calibrated with weak lensing (WL), is $M_{500,\mathrm{c}}=6.75_{-0.87}^{+0.73}\times10^{14}\,\mathrm{M}_{\odot}$ \citep{bocquet19}. While several previous works noted an arc-like feature in the core of ACTCL0330 \citep[][]{rose02,werner07,menanteau10,nord16,diehl17,odonnel22}, the ground-based imaging available at the time was not sufficient to resolve multiple images. Now, in this work, the new \textit{Roman} imaging and grism spectroscopy of the field enables us to for the first time resolve several strongly lensed arcs in ACTCL0330, and to conduct a proper SL analysis, foreshadowing the unprecedented potential \textit{Roman} has to assemble a large sample of well-studied and constrained SL clusters in the coming years.

This letter is organized as follows: The observations are described in section~\ref{sec:data}, and we present our SL modeling analysis in section~\ref{sec:SL}. Our results are then discussed in section~\ref{sec:conclusion}, where we also forecast \textit{Roman}'s potential for cluster lensing. Throughout this work, we assume a flat $\Lambda$CDM cosmology with $H_0=70$ km s$^{-1}$ Mpc$^{-1}$, $\Omega_{\Lambda}=0.7$, and $\Omega_\mathrm{m}=0.3$. Magnitudes are quoted in the AB system \citep{oke83} and uncertainties are $1\sigma$ unless stated otherwise.

\section{Observations and data} \label{sec:data}

\begin{figure*}
    \includegraphics[width=\textwidth]{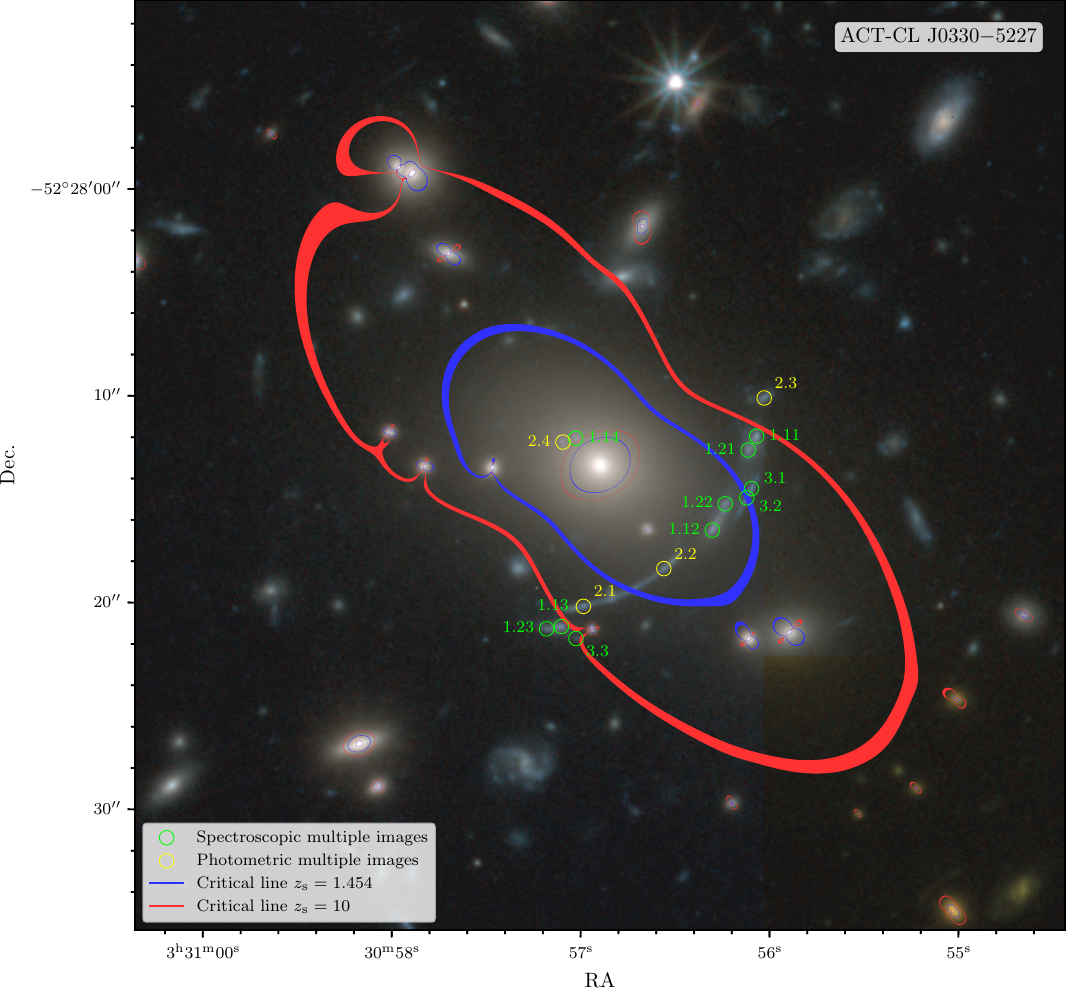}
    \caption{Color-composite image of the center of ACTCL0330 ($45''\times45''$) made from the \textit{Roman}/WFI imaging (Blue: F062+F106; Green: F158; Red: F213). The high resolution of the \textit{Roman} imaging, of similar order as that of the HST, cleanly separates individual multiple images and beautifully resolves the lensed arcs in ACTCL0330 (see also Fig.~\ref{fig:arcs} for a zoom-in). Multiple images identified in our SL analysis (section~\ref{sec:multiple-images}) are shown in green (spectroscopic) and yellow (photometric). We also overlay the critical lines of our SL mass model of ACTCL0330 (see section~\ref{sec:SL}) at source redshifts $z_{\mathrm{s}}=1.454$, corresponding to multiple image system~1, and $z_{\mathrm{s}}=10$.}
    \label{fig:cluster}
\end{figure*}

We use the \textit{Roman} Wide Field Instrument \citep[WFI;][]{schlieder24} imaging observations in the field of Abell~3128, obtained as part of the \textit{Roman} commissioning program (Program-ID: 1061). These include images in five filters, F062, F106, F146, F158, and F213, covering wavelengths from $0.5\,\mu\mathrm{m}$ to $2.3\,\mu\mathrm{m}$. Exposure times are 1\,h each in F106, F158, and F213, 2.2\,h in F062, and 0.75\,h in F146, translating to measured $5\sigma$ point-source depth of 27.9, 27.7, 26.4, 28.4, and 28.2 magnitudes respectively. We create $3'\times3'$ cutouts of $0.055''$ per pixel scale around the brightest cluster galaxy (BCG) of ACTCL0330 using the level~3 mosaics on the \texttt{Mikulski Archive for Space Telescopes} (\texttt{MAST}) and use these throughout. A composite-color image of ACTCL0330 made from the \textit{Roman} images can be seen in Fig.~\ref{fig:cluster}. It beautifully shows the SL features in ACTCL0330, resolving several knots in each arc which had not been observed before \textit{Roman}, and thus illustrates that \textit{Roman} observations are adequate for SL science. We process the imaging data with our own pipeline and create a source catalog following the successful procedure used for 60 SL galaxy clusters in the Vast Exploration for Nascent, Unexplored Sources (VENUS) survey (JWST GO~6882; PIs: S.~Fujimoto and D.~Coe; Fujimoto et al.\ in prep.). Photometric redshifts are derived with \texttt{eazy} \citep{brammer08}. The details of our image processing and photometric catalog are given in appendix~\ref{app:catalog}, and we further refer the reader to \citet{kokorev26_venus} for the details of the VENUS photometric pipeline, and to \citet{kokorev26_roman} for the modifications made for \textit{Roman}.

In this work, we also make use of the slitless spectroscopy that was obtained with the \textit{Roman}/WFI grism at wavelengths $\lambda\sim1.0-1.95\,\mu$m, which is also part of the commissioning program. The grism data were taken in two visits with position angles differing by $10^\circ$, each consisting of dithered 190\,s exposures, totaling 1902\,s of exposure time on the center of ACTCL0330. We process the level~2 calibrated grism products (\texttt{romancal} v1.2.0) using our own custom pipeline, which is based on \texttt{grizli} \citep{brammer19,brammer21}, and \citet{sun22} and \citet{sun23}, and was adapted to the \textit{Roman}/WFI grism. All the details of our \textit{Roman} grism reduction and spectral extraction can be found in appendix~\ref{app:grism}, and the \textit{Roman} slitless spectroscopy pipeline used here will be published in Rinaldi et al.\ (in prep.).

Ancillary space-based data that we use in this work include the public \textit{Euclid} \citep{euclid25} imaging in the VIS, Y, J, and H bands \citep[\textit{Euclid} DR1; ][]{euclid26a,euclid26b,euclid26c}, of which we also make $3'\times3'$ cutouts centered on the BCG. While the \textit{Euclid} data are shallower, and of lower resolution than the \textit{Roman} imaging, the wavelength and spatial coverage is essential for our cluster cluster member selection described in section~\ref{sec:cluster-members}.

\subsection{Cluster member selection} \label{sec:cluster-members}
We conduct a photometric selection of cluster member galaxies using the cluster's red sequence \citep[e.g.][]{repp18} in both the \textit{Roman} F062-F106, and the \textit{Euclid} VIS-Y bands. These are chosen because they straddle the 4000\,\AA-break at the spectroscopic redshift of ACT-CL J0330-5227, $z_{\mathrm{d}}=0.44$. We add the \textit{Euclid} color selection because the \textit{Roman} F062-image does not cover the entire $3'\times3'$ area of the full \textit{Roman} footprint. Galaxies are selected as cluster members if they lie within a $\pm3\sigma$ band around the linear fit to both red sequences, or only VIS-Y where there is no F062 coverage. We note that the photometric redshifts fail to recover the cluster redshift within $\Delta z<0.1$. We also apply a magnitude cut of $m_{\mathrm{F158}}<22$ in the \textit{Roman} F158-band since only the brightest cluster galaxies significantly contribute to its SL signal. We further eliminate stars from the selection by their compactness in F158, and their blue locus in J-F213 color. This selection results in 124 cluster members in ACTCL0330. The red-sequence selection is shown in Fig.~\ref{fig:cluster-members} in appendix~\ref{app:catalog}.

\subsection{Multiple images} \label{sec:multiple-images}

\begin{figure}
    \centering
    \includegraphics[width=\columnwidth]{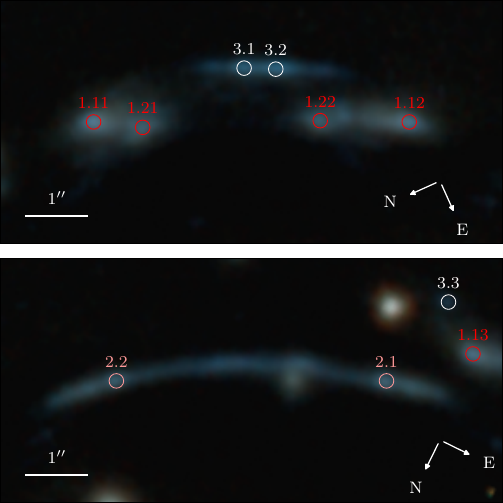}
    \caption{\textit{Roman} color-image cutouts ($8''\times4''$) of the main tangential arcs of multiple image systems~1 and~3 (top), and~2 (bottom). The color image is the same as in Fig.~\ref{fig:cluster}, but here the extended light of the BCG is subtracted out. Image system~1 clearly separates into two distinct clumps, systems~1.1 and 1.2, illustrating the HST-like resolving power of \textit{Roman}.}
    \label{fig:arcs}
\end{figure}

\begin{figure*}
    \includegraphics[width=\textwidth]{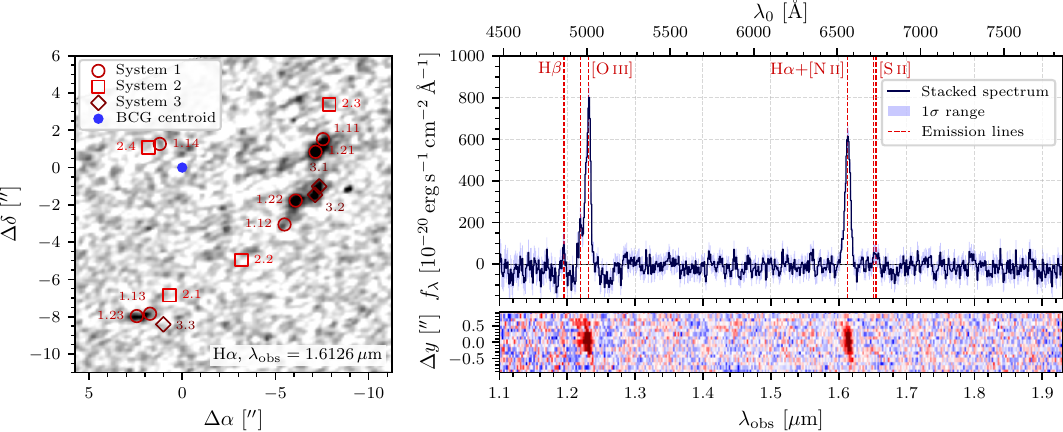}
    \caption{\textit{Roman}/WFI grism spectroscopy of multiple-image system~1 in ACTCL0330. \textit{Right}: Stacked spectrum from all three images 1.11, 1.12, and 1.13 (black) with its uncertainty range (blue). The spectrum shows strong emission features ($>10\sigma$ in each image) of H$\alpha$ and H$\beta$, and the [O\,\textsc{iii}]$\lambda\lambda4959,5007$\AA-doublet at $z=1.454\pm0.004$, as well as a tentative [S\,\textsc{ii}]$\lambda\lambda6716,6731$\AA\ detection, confirming the \textit{Gemini}/GMOS redshift previously measured from the ground \citep{nord16}. \textit{Left}: H$\alpha$-map centered on the cluster center from \textit{Roman} grism. Multiple images are overlaid in red and the centroid of the BCG, representative of the cluster center, in blue. The map clearly shows the H$\alpha$-emission in all three images of system~1, and of the two brighter (more magnified) images of system~3.}
    \label{fig:sys1_spectrum}
\end{figure*}

\begin{table}
\centering
\caption{Multiple images detected in ACTCL0330.}
\label{tab:multiple-images}
\begin{tabular}{lcccc}
\hline\hline
ID      &   R.A. [Deg.]  &   Dec. [Deg.]  &   $z_{\mathrm{spec}}$ &   $z_{\mathrm{phot}}$ [68\,\%]\\
\hline
1.11    &   52.7338120   &   -52.4698409  &   $1.454$            &   $1.52$~[$0.55, 1.53$]\\
1.12    &   52.7347532   &   -52.4711127  &   $1.454$            &   $1.29$~[$0.60, 1.31$]\\
1.13    &   52.7380432   &   -52.4724428  &   $1.454$            &   $1.52$~[$0.55, 1.53$]\\
1.14    &   52.7378040   &   -52.4699149  &   -                  &   -\\
1.21    &   52.7339945   &   -52.4700291  &   $1.454$            &   $1.52$~[$1.51, 1.62$]\\
1.22    &   52.7344792   &   -52.4707563  &   $1.454$            &   $1.52$~[$1.51, 1.61$]\\
1.23    &   52.7383686   &   -52.4724778  &   $1.454$            &   -\\\hline
2.1     &   52.7375660   &   -52.4721673  &   -                  &   $1.44$~[$0.60, 1.56$]\\
2.2     &   52.7358068   &   -52.4716412  &   -                  &   $1.52$~[$0.51, 1.53$]\\
2.3     &   52.7336608   &   -52.4693250  &   -                  &   -\\
2.4     &   52.7380819   &   -52.4699679  &   -                  &   -\\\hline
3.1     &   52.7339048   &   -52.4705451  &   $1.454$            &   $1.53$~[$0.09, 1.72$]\\
3.2     &   52.7340060   &   -52.4706708  &   $1.454$            &   -\\
3.3     &   52.7377177   &   -52.4726009  &   -                  &   $1.53$~[$0.42, 1.55$]\\\hline\hline
\end{tabular}
\par\noindent
\begin{justify}
-- \texttt{Note:} \textit{Column~1}: Multiple image ID; \textit{Columns 2 and 3}: Right ascension and declination in degrees; \textit{Column 4}: Spectroscopic redshifts; \textit{Column 5}: Photometric redshifts from our source catalog (see section~\ref{sec:data}). Images without en entry are not detected in the catalog.
\end{justify}
\end{table}

The \textit{Roman} data clearly reveal multiple spatially-resolved and distinct arcs (see Fig.~\ref{fig:cluster}), as well as several resolved clumps embedded in the arc. The two brightest arcs were previously known from ground-based imaging \citep[e.g.][]{rose02,werner07,menanteau10,nord16,diehl17,jacobs19,odonnel22}, but taken as a single system of multiple images due to the low spatial resolution of ground-based observations. With \textit{Roman}/WFI, we can now clearly distinguish the two multiple image systems, which we name system~1 and system~2. System~1 is made-up of two distinguished knots which we designate as individual sources in our SL mass modeling (see section~\ref{sec:SL}), systems 1.1 and 1.2. A third, bluer multiple image system, system~3, is visible just west of system~1. All three multiple image systems are in a classical tangential 3-image configuration, shown in detail in Fig.~\ref{fig:arcs}, and we detect a fourth image close to the BCG for both systems~1.1 and 2 (see Fig.~\ref{fig:cluster}), identified by their color resemblance to the tangential arcs.

While a spectroscopic redshift of the `the arc' in ACTCL0330 was obtained by \citet{nord16} using the Gemini Multi-Object Spectrograph (GMOS) on the \textit{Gemini} South Telescope, finding it to lie at $z_{\mathrm{s}}=1.4541\pm0.0001$ by its H$\alpha$ line, their GMOS slit covered all of systems~1 and~2, making it impossible to tell which system their H$\alpha$-detection belongs to. Here, thanks to the \textit{Roman}/WFI grism spectroscopy (see section~\ref{sec:data}), we are able to independently verify it and determine that the emission line comes from system~1. As can be seen in Fig.~\ref{fig:arcs}, all three images of system~1 display strong H$\alpha$ emission, at $>10\sigma$. In addition, we detect H$\beta$ and the [O\,\textsc{iii}]$\lambda\lambda4959,5007$\AA- and [S\,\textsc{ii}]$\lambda\lambda6716,6731$\AA-doublets. Fitting all emission lines jointly, we obtain a redshift of $z=1.454\pm0.004$, in agreement with the GMOS measurement. We furthermore find emission lines at the same redshift at the locations of system~3 (see Fig.~\ref{fig:sys1_spectrum}), which means that it also lies at $z=1.454\pm0.004$. This result beautifully illustrates how both \textit{Roman} imaging and spatially resolved grism spectroscopy can detect and resolve SL features and have the potential to revolutionize the field as we will discuss further in section~\ref{sec:conclusion}. We however do not detect any significant spectral features at the locations of system~2.

All multiple images identified in this work are listed in Tab.~\ref{tab:multiple-images}. While the photometric redshift estimates from our catalog (see section~\ref{sec:data} and appendix~\ref{app:catalog}) for systems~2 a priori also place it at a similar redshift, these cannot be taken as certain since they are based on broad-band photometry only. Finally, we also note that all three multiple image systems constitute caustic-crossing arcs, which means that time-monitoring on their critical lines could reveal extremely lensed stars magnified into the detection limit when they cross the caustic \citep[e.g.][]{fudamoto25}.

\section{Strong lensing mass model} \label{sec:SL}

\begin{table}
\centering
\caption{Median of the posterior parameter distribution from our SL analysis of ACTCL0330. Reported uncertainties are $1\sigma$ errors.}
\label{tab:SL_result}
\begin{tabular}{lc}
\hline\hline
Parameter               &   Value \\
\hline
\multicolumn{2}{c}{\textit{Cluster-scale DM halo}}\\
\hline
$\sigma_v$              &   $1161\pm153\,\mathrm{km/s}$\\
$r_{\mathrm{c}}$        &   $163\pm35$\,kpc\\
$e$                     &   $0.5\pm0.1$\\
$\phi$                  &   $0.83\pm0.03$\\
\hline
\multicolumn{2}{c}{\textit{Cluster galaxies}}\\
\hline
$w_{\mathrm{BCG}}$      &   $14\pm5$\\
$\sigma_{v,\star}$      &   $142\pm14\,\mathrm{km/s}$\\
$r_{\mathrm{tr,\star}}$ &   $6\pm5$\,kpc\\
\hline
\multicolumn{2}{c}{\textit{Multiple image redshifts}}\\
\hline
$z_{\mathrm{system~2}}$ &   $1.46\pm0.03$\\\hline
\hline
\end{tabular}
\par\noindent
\begin{justify}
-- \texttt{Note:} The lens model is registered to the \textit{Roman} pixel scale of $0.055''\,\mathrm{pix}^{-1}$.
\end{justify}
\end{table}

We model the total mass distribution of ACTCL0330 with the SL mass modeling code \texttt{AstroLensPy} \citep[\texttt{ALP}][]{allingham26a,allingham26b}, which is a \texttt{Python} version of the revised analytic parametric method by \citet{zitrin15a}, and which was recently used to model the 60 SL clusters of the VENUS survey \citep{allingham26b} with JWST. The ACTCL0330 SL model has two components: One smooth DM halo, parametrized as a pseudo isothermal elliptical mass distribution \citep[PIEMD;][]{kassiola93}, and the 124 cluster member galaxies (see section~\ref{sec:cluster-members}) which are parametrized as dual pseudo-isothermal elliptical potentials \citep[dPIEs;][]{eliasdottir07}. The cluster member galaxy parameters are scaled by their F158 luminosity to the luminosity of a reference galaxy $L_{\star}$ ($M_{\star}=-22$), following e.g.\ the Faber-Jackson relation \citep{faber76}, which is a common approach in SL mass modeling \citep[e.g.][]{halkola06,jullo07,monna14}. We refer the reader to \citet{zitrin15a}, \citet{furtak23c}, \citet{allingham26a} and \citet{allingham26b} for the details of the parametrization and the implementation of the code.

In our model of ACTCL0330, the cluster-scale DM halo has four free parameters, the velocity dispersion $\sigma_v$, core-radius $r_\mathrm{c}$, and ellipticity $e$ and rotation angle $\phi$. The center is fixed on the BCG's centroid. We also leave the weight of BCG $w_{\mathrm{BCG}}$ as a free parameter, effectively allowing the luminosity to be rescaled as $L_{\rm BCG} \to w_{\rm BCG} L_{\rm BCG}$ in the scaling relations. Other free parameters are the cluster galaxy reference velocity dispersion $\sigma_{\star}$ and truncation radius $r_{\mathrm{tr},\star}$, the reference core radius being fixed to $r_{\mathrm{c},\star}=0.2\,\mathrm{kpc}$, and the redshift of multiple image system~2 (systems~1 and~3 are fixed to the spectroscopic redshift measured in section~\ref{sec:multiple-images}). This makes a total of 8 free parameters. We constrain our model with the 14 multiple images of 4 sources described in section~\ref{sec:multiple-images} and listed in Tab.~\ref{tab:multiple-images}, three of which have spectroscopic redshifts (systems~1.1, 1.2, and 3). We also force the parity of system~3. The model is optimized in the lens plane, using the Newton-Raphson approximation implemented in \texttt{ALP} \citep{allingham26b}, with 100 Monte-Carlo-Markov Chains (MCMC) of 10000 steps each using the \texttt{emcee} package \citep{foreman-mackey13}.

Our final SL model of the cluster fits the multiple image positions with a reduced lens-plane $\chi^2=1.03$, and achieves an average image reproduction error of $\Delta_{\mathrm{RMS}}=0.19''$. The critical lines of our SL model are over-plotted on the \textit{Roman} color-image of the cluster in Fig.~\ref{fig:cluster}. We find ACTCL0330 to be a relatively modest gravitational lens with a critical area of $A_{\mathrm{crit}}=0.05\pm0.01\,\mathrm{arcmin}^2$ for a source at $z_{\mathrm{s}}=2$ ($A_{\mathrm{crit}}=0.13\pm0.02\,\mathrm{arcmin}^2$ at $z_{\mathrm{s}}=10$), resulting in an effective Einstein radius of $\theta_{\mathrm{E}}=7.9''\pm0.8''$ ($\theta_{\mathrm{E}}=12''\pm1''$ at $z_{\mathrm{s}}=10$). These curves enclose a total mass of $M(<\theta_{\mathrm{E}})=(1.2\pm0.2)\times10^{13}\,\mathrm{M}_{\odot}$ ($M(<\theta_{\mathrm{E}})=(2.3\pm0.3)\times10^{13}\,\mathrm{M}_{\odot}$ at $z_{\mathrm{s}}=10$), and we measure a total SL mass of $M(<200\,\mathrm{kpc})=(1.2\pm.0.2)\times10^{14}\,\mathrm{M}_{\odot}$. This results in a magnified area $\mu>3$ of $A(\mu>3)=(1.1\pm0.1)\,\mathrm{arcmin}^2$ for a source at $z_{\mathrm{s}}=10$ in the lens plane. The median parameters from the posterior distribution of our model, along with their $1\sigma$ errors, are reported in Tab.~\ref{tab:SL_result}. The model redshift of system~2 is consistent with the photometric redshift estimates reported in Tab.~\ref{tab:multiple-images}, and we find it to lie at the same redshift as the spectroscopically confirmed systems~1 and~3. Our SL model's Einstein radius is consistent with previous measurements. While there has not been any full SL mass modeling analysis of ACTCL0330 prior to this work, several recent studies report an Einstein radius of $\theta_{\mathrm{E}}\sim6.1'$ for the arc ($z_\mathrm{s}=1.454$) visible in ground-based imaging, and an enclosed mass of $M(<\theta_{\mathrm{E}})=(9.0\pm3.7)\times10^{12}\,\mathrm{M}_{\odot}$, measured by determining the distance between the arc and the BCG \citep{nord16,diehl17,odonnel22} \citep{nord16}. For the same source redshift, our SL model finds a similar Einstein radius of $\theta_{\mathrm{E}}=6.4'\pm0.6'$, with an enclosed mass of $M(<\theta_{\mathrm{E}})=(9\pm1)\times10^{12}\,\mathrm{M}_{\odot}$, consistent with the previous measurements.

Our SL mass model maps, as well as multiple image and cluster member catalogs are publicly available at: \dataset[doi:10.5281/zenodo.25246156]{https://doi.org/10.5281/zenodo.25246156}.

\section{Discussion and conclusion} \label{sec:conclusion}

\begin{figure}
    \centering
    \includegraphics[width=\columnwidth]{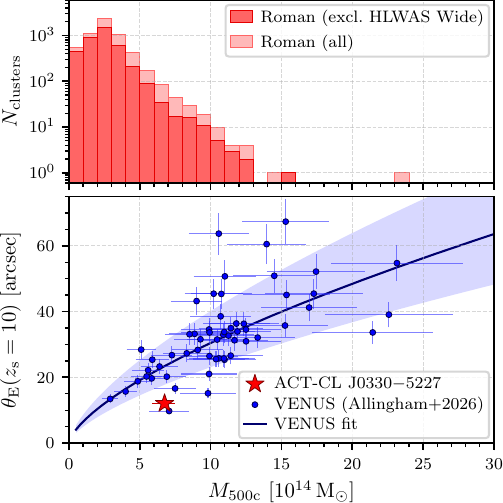}
    \caption{The bottom panel shows our measured Einstein radius of ACTCL0330, $\theta_{\mathrm{E}}=12''\pm1''$ at $z_{\mathrm{s}=10}$, in relation to its SZ-inferred mass, $M_{500,\mathrm{c}}=6.75_{-0.87}^{+0.73}\times10^{14}\,\mathrm{M}_{\odot}$ \citep{bocquet19}, in red. For comparison, we show the JWST VENUS results by \citet{allingham26b}, and their empirical fit, in blue. In the top panel, we show a statistic of SZ and X-ray derived $M_{500,\mathrm{c}}$ masses of galaxy clusters in the footprints of planned \textit{Roman} surveys.}
    \label{fig:roman_clusters}
\end{figure}

In this work, we successfully used the very first \textit{Roman}/WFI imaging and spectroscopy, from the commissioning program, to conduct an SL mass modeling analysis of the galaxy cluster ACT-CL J0330-5227 at $z_{\mathrm{d}}=0.44$. We detect three multiply-imaged arcs in the WFI imaging and measure the redshift of systems~1 and~3, $z=1.454\pm0.004$, with the WFI slitless grism spectroscopy. Our parametric SL model of the cluster, derived with the \texttt{ALP} code, has an average image reproduction error of $\Delta_{\mathrm{RMS}}=0.19''$ and finds ACTCL0330 to have an effective Einstein radius of $\theta_{\mathrm{E}}=7.9''\pm0.8''$ for a source at $z_{\mathrm{s}}=2$ ($\theta_{\mathrm{E}}=12''\pm1''$ at $z_{\mathrm{s}}=10$).

Placing this result into context and comparing it to the VENUS SL modeling results \citep{allingham26b} in Fig.~\ref{fig:roman_clusters}, ACTCL0330 is a relatively small lens compared to its SZ-derived $M_{500,\mathrm{c}}$-mass ($M_{500,\mathrm{c}}=6.75_{-0.87}^{+0.73}\times10^{14}\,\mathrm{M}_{\odot}$, \citealt{bocquet19}), similar to the smallest VENUS clusters. That being said, \textit{Roman}'s commissioning data confirm that the wide-field imaging and spatially-resolved slitless grism spectroscopy are ideally-suited to conduct SL mass modeling of a galaxy cluster from scratch, including spectroscopic confirmation of SL features. The latter in particular has been shown to be crucial for accurate SL mass modeling \citep[e.g.][]{meneghetti17,acebron17,acebron18}. Another caveat of SL mass modeling that is eliminated by \textit{Roman}, is the possibility of large cluster structures beyond the field of view, which have been shown to strongly affect magnification values \citep[e.g.][]{acebron17}. With HST and JWST, several well-known SL clusters were revealed to have massive extended structures several arc-minutes beyond the initial field of view, e.g. Abell~2744 \citep[e.g.][]{medezinski16,mahler18,furtak23c} or MACS~J0600.1-2008 \citep{furtak24c}. With \textit{Roman}'s unprecedented field of view, any such structures would be observed simultaneously to the cluster core. In ACTCL0330 for example, we do not see any extended cluster structures in the \textit{Roman}-imaging, apart for a slight concentration of cluster members $50''$ ($290$\,kpc) to the south-west of the BCG, which is already taken into account in our model.

Now that we have demonstrated the power of lensing with \textit{Roman}, what should we expect from this new era? In order to predict the potential for SL studies with \textit{Roman}, we have assembled a compilation of SZ and X-ray detected galaxy clusters across the whole sky from ACT DR6 \citep{aguena26}, the SPT \citep{bleem15,bleem20,bleem26}, eROSITA \citep{bulbul24,kluge24}, and \textit{Planck} \citep{planck16_xxvii}, and cross-matched it with the footprints\footnote{Available through StScI at: \url{https://github.com/spacetelescope/roman_notebooks}} of the public \textit{Roman} surveys planned for the next five years \citep{roman_surveys,roman_GPS}. As a result, we find that while a total of 6498 clusters will be observed with \textit{Roman}, most of them are on the low-mass end of the distribution, as is shown in the top panel of Fig.~\ref{fig:roman_clusters}. Assuming that a cluster needs to have roughly $M_{500,\mathrm{c}}\gtrsim5\times10^{14}\,\mathrm{M}_{\odot}$ to be significantly SL \citep[e.g.][see also Fig.~\ref{fig:roman_clusters}]{allingham26b}, this leaves 181 clusters, all of them in the High-Latitude Wide-Area Survey \citep[HLWAS;][]{hlwas26} medium tier, and 192 more in the HLWAS-wide survey, potentially increasing the total number of known and modeled SL clusters several-fold. Though we note that clusters only covered by HLWAS-wide (F158 imaging only, and no grism spectroscopy) will need follow-up observations in order to allow accurate SL mass modeling, the HLWAS-wide coverage will still enable us to determine whether a cluster is SL or not \citep[as does e.g.\ JWST's SLICE survey;][]{cerny26}. Using empirical relations derived by \citet{allingham26b}, we use the SZ- and X-ray-derived $M_{500,\mathrm{c}}$-masses to predict the total area magnified $\mu>3$ at $z_{\mathrm{s}}=10$ by these \textit{Roman} clusters, finding $\sim1690\,\mathrm{arcmin}^2$, i.e. about the same size as the JWST Cosmic Origins Survey \citep[COMSOS-Web;][]{casey23}. 

That being said, we caution here that this relation is purely empirical, has a large scatter ($\pm0.24$\,dex, \citealt{allingham26b}), and that there is no direct relation between the $M_{500,\mathrm{c}}$ of a galaxy cluster and its SL signal, meaning that single clusters can have much larger or much smaller magnified areas than predicted here. We also caution that the cluster redshift can strongly impact the SL signal at fixed $M_{500,\mathrm{c}}$. Nonetheless, this gives a rough illustration of the tremendous potential that \textit{Roman} has for the future of SL studies. With hundreds of new SL clusters will come the potential to push the frontier of observability out to the faintest objects at high redshifts \citep[e.g.][]{kokorev26_venus}, and to detect multiply-imaged quasars that can be probed for variability \citep[e.g.][]{golubchik24}. New multiply-imaged SNe will enable us to place constraints on cosmology on intermediate distance scales \citep[e.g.][]{pascale24}. In that context, we note that 45 of the SZ-detected clusters, and 3 of the $M_{500,\mathrm{c}}>\times10^{14}\,\mathrm{M}_{\odot}$ ones, lie in \textit{Roman}'s High-Latitude Time-Domain Survey (HLTDS). Finally, new caustic-crossing arcs at different redshifts, such as the ones detected in ACTCL0330 (see Fig.~\ref{fig:arcs}), will provide new laboratories in which to search for and study extremely lensed single stars out to cosmological distances \citep[e.g.][]{fudamoto25}.

In conclusion, the advent of \textit{Roman} is initiating a new era in SL studies where the number of lenses is no longer limited due to lack of space-based imaging and spectroscopy. In the coming decade, the size of SL cluster samples, and samples of lensed high-redshift objects behind them, followed-up with JWST, and the upcoming generation of 40\,m-class telescopes such as ESO's Extremely Large Telescope (ELT), will no longer be limited to small numbers and thus no longer be subject to cosmic variance as strongly as until now.

%% Please use the acknowledgment and contribution environments. This will 
%% be anonomyized when the "anonymous" style option is used. 
\begin{acknowledgments}
      The authors warmly thank and congratulate the \textit{Roman} teams at NASA, StScI, and IPAC, and everyone who worked on the telescope, for making this science possible. L.J.F, V.K., and P.R. acknowledge support from the University of Texas at Austin Cosmic Frontier Center. AZ acknowledges support by the Israel Science Foundation Grant No. 864/23.

      This work is based on observations made with the NASA \textit{Nancy Grace Roman Space Telescope}. The data were obtained from the \texttt{Mikulski Archive for Space Telescopes} at the Space Telescope Science Institute, which is operated by the Association of Universities for Research in Astronomy (AURA), Inc., under NASA contract NAS5-26555 for \textit{Roman}. The observations used here are associated with the Commissioning Program, Program~ID 1061. \textit{Roman} is supported by NASA's Science Mission Directorate. This work also made use of the \textit{Euclid} DR1 data from the \textit{Euclid} mission of the European Space Agency (ESA), 2026\footnote{\url{https://doi.org/10.57780/esa-d079c51}}.

      The resulting SL mass model of this work, as well as cluster member and multiple image catalogs, are publicly available under \dataset[doi:10.5281/zenodo.25246156]{https://doi.org/10.5281/zenodo.25246156}.\\
\end{acknowledgments}

%\begin{contribution}
%[...].
%\end{contribution}

\facilities{\textit{Nancy Grace Roman Space Telescope}, \textit{Euclid}.}

\software{This research made use of \texttt{Astropy},\footnote{\url{http://www.astropy.org}} a community-developed core Python package for Astronomy \citep{astropy13,astropy18}, as well as the packages \texttt{NumPy} \citep{vanderwalt11}, \texttt{SciPy} \citep{virtanen20}, \texttt{Matplotlib} \citep{hunter07}, \texttt{emcee} \citep{foreman-mackey13}, \texttt{SEP} \citep{bertin96,barbary16}, \texttt{eazy} \citep{brammer08}, and \texttt{grizli} \citep{brammer19,brammer21}.}


\appendix

\section{Image processing and source catalog} \label{app:catalog}

% Vasily: Delete this if you don't need it.
\begin{table}
\centering
\caption{Source detection parameters used in \texttt{SEP}.}
\label{tab:detection}
\begin{tabular}{lc}
\hline\hline
Parameter & Value \\
\hline
Detection bands       & F146, F158, F213 \\
Background mesh       & 32 pix ($1.8''$) \\
Detection threshold   & $2.5\sigma$ \\
Minimum area          & 5 pix \\
Filter FWHM           & 2.7 pix \\
Deblending thresholds & 32 \\
Deblending contrast   & $10^{-4}$ \\
\hline
\end{tabular}
\end{table}

The \textit{Roman} level~3 products are full-depth co-adds of all exposures in a given filter, delivered in $\sim4.6'$ sky cells with a common tangent-plane projection and a pixel scale of $0.055''$. Our $3'\times3'$ around the BCG of ACTCL0330 lies at the intersection of four such cells. Since the images are already on a common pixel grid, we can stitch them together without any additional resampling. In the overlapping regions we take the pixels from the cell whose center is nearest. The level~3 mosaics are not sky-subtracted, and we find that the individual cells have different background levels. We measure the relative offsets between the cells in the overlapping regions, correct for them, and subtract a constant sky level from the resulting mosaic.

To remove the remaining spatially varying background, we follow the procedure developed for the VENUS survey, which makes use of the spatial autocorrelation of pixels (Moran's~$I$). We divide the image into $15\times15$ pixel boxes and compute Moran's~$I$ in each box (see \citealt{kokorev26_venus} and Fujimoto et al.\ in prep.). We use the 40\,\% of boxes with the lowest autocorrelation to sample the background, which we then interpolate across the full mosaic and subtract. This step helps remove the extended halos of bright cluster galaxies, intracluster light, and scattered light. We apply the same procedure to the \textit{Euclid} MERge Processing Function \citep[MER;][]{euclid26d} cutouts.

We check the relative astrometry between the bands using compact galaxies in the field. We find that F062, F106, F146, and F158 agree to within 5\,mas and adopt these as our reference frame. For F213 we measure an offset of $(-19.5,-1.7)$\,mas in (RA, Dec), which we correct with a sub-pixel Fourier shift. We also find an offset of $(+21.3,-0.2)$\,mas in the \textit{Euclid} MER images relative to \textit{Roman}. We correct the WCS of the \textit{Euclid} images before resampling them onto the $0.055''$ \textit{Roman} pixel grid using flux-conserving bilinear interpolation.

We construct empirical PSFs in all nine bands using stars selected from a larger $8.25'\times8.25'$ region, following established procedures \citep[e.g.,][]{whitaker14,kokorev26_venus}. We convolve the images to the broadest PSF (NISP $H$) using kernels generated with \texttt{pypher} \citep{boucaud16}. We check the quality of the PSF matching by comparing stellar colors measured in $0.5''$ and $2''$ apertures.

We perform source detection with \texttt{SEP} \citep{bertin96,barbary16} on an inverse-variance-weighted stack of F146, F158, and F213. The detection parameters are listed in \autoref{tab:detection}. We use a relatively small background mesh to better separate the arcs from the light of the lensing galaxies. We retain the individual knots of each arc in the catalog, but also include a single entry for each arc by merging its segmentation regions.

We measure isophotal fluxes in all nine PSF-matched bands using the same segmentation map. For each source we estimate the local background in an annulus around its segment, masking all other sources. This is particularly important for sources in the vicinity of bright cluster galaxies, where some residual light remains. To account for correlated noise introduced during resampling and PSF matching, we rescale the pipeline uncertainties in each band by the ratio of the measured to the predicted noise in empty $0.5''$ apertures. Our final catalog contains 2367 individual segments and 5 merged arcs.

We estimate photometric redshifts with \texttt{EAZY} \citep{brammer08}, using the \texttt{corr\_sfhz\_13} template set and the default template error function. We assume a Galactic reddening of $E(B-V)=0.014$ and do not impose a magnitude prior. For 8 sources we find spectroscopic redshifts in NED\footnote{\url{https://ned.ipac.caltech.edu}} within a matching radius of $0.5''$, which we adopt in place of the photometric redshifts.

\begin{figure*}
    \includegraphics[width=\textwidth]{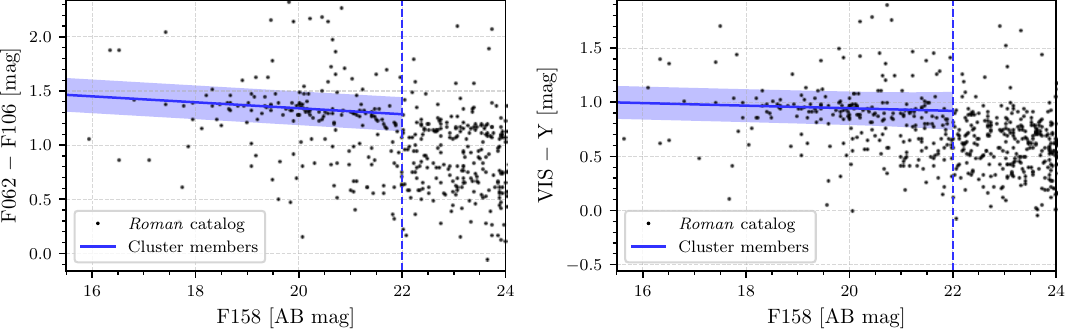}
    \caption{Photometric red-sequence selection of cluster members in ACTCL0330 using the \textit{Roman} and \textit{Euclid} rest-frame optical and NIR photometry. Objects in the catalog are shown as black dots, and the cluster member selection window is shown in blue.}
    \label{fig:cluster-members}
\end{figure*}

We proceed to select cluster member galaxies of ACTCL0330 at $z=0.44$ using the photometric red-sequence selection described in section~\ref{sec:cluster-members}. The resulting color-magnitude diagrams are shown in Fig.~\ref{fig:cluster-members}.

\section{\textit{Roman} grism data and spectral extraction} \label{app:grism}
For the \textit{Roman}/WFI slitless grism spectroscopy, we start from the level-2 calibrated grism exposures (\texttt{romancal} v1.2.0) and perform all subsequent steps with our own pipeline, which follows the forward-modeling approach of \texttt{grizli} \citep{brammer19, brammer21} and of \citet{sun22, sun23}, adapted to the \textit{Roman}/WFI grism. A full description of the pipeline will be given in Rinaldi et al.\ (in prep.). The data consist of ten grism exposures taken in two visits at position angles of $\sim105^\circ$ and $\sim115^\circ$, covering $1.0$--$1.95\,\mu$m at $\sim1.09$\,nm\,pix$^{-1}$ (0.11\arcsec\,pix$^{-1}$). In each exposure we subtract a smoothed, per-detector sky template scaled to the data, and remove the residual row-to-row striping with a running median along the rows of each amplifier, which is computed after masking sources.

Each source is described by its morphology in the F146 imaging and dispersed along its trace using the CRDS grism optical model and sensitivity. In these early data, the predicted traces are offset from the observed ones by up to $\sim100$\,pix across the dispersion axis and $\sim$20--30\,pix along it. We find that these offsets do not come from the astrometry. Instead, they come from the optical model, whose mapping of the focal plane is off by $\sim$1\,\% in plate scale and rotation. As a result the offsets depend smoothly on the position of the source in the focal plane $(V_2,V_3)$. We therefore correct the model globally. After the correction, the residuals are 0.15\,pix across and 0.7\,pix along the dispersion. The correction also fixes the wavelength zero point, which in the uncorrected model is off by $\sim20$\,pix ($\sim1.3\%$) at the position of sources in exam. The emission lines of a $z=0.653$ galaxy (H$\alpha$, [S\,\textsc{iii}]$\lambda\lambda9069,9531$\AA, He\,\textsc{i}\,$\lambda10830$\AA) show that the dispersion scale is accurate to $\sim0.4\,\%$ from the blue to the red end.

In order to measure multiple image redshifts (see section~\ref{sec:multiple-images}), we fit all pixels around each target (in all exposures at once) with a linear model of the full scene. The target is represented by its high-pass-filtered F146 morphology. The scene also includes the BCG, the rest of the lensed arc, every neighbor brighter than $\mathrm{F146}=26$\,magnitudes within $\pm16\arcsec$, and a planar background for each exposure. To isolate the emission lines, we subtract the continuum of the target. The cleaned exposures are rectified along the trace of each image, combined with inverse-variance weights per visit and over both visits, and extracted with a 7-pixel ($0.77\arcsec$) boxcar. The 1D-spectra are flux-calibrated in $f_\lambda$ with the sensitivity and corrected for the fraction of the F146 flux of each image that falls inside the aperture.

We measure redshifts by fitting the 2D-spectra of all images and both visits together with {\tt grizli}. Each clump has the same redshift but its own small spatial offset, since in slitless data an offset of the gas from the starlight shifts its lines along the dispersion axis. We fit H$\beta$, [O\,\textsc{iii}]$\lambda\lambda4959,5007$\AA\ and H$\alpha$+[N\,\textsc{ii}].

Finally, line maps are built by back-projecting the continuum-subtracted exposures onto the 0.055\arcsec\ grid of the \textit{Roman} imaging. For each sky pixel and exposure, we find where light at the observed line wavelength lands on the detector, using the corrected trace model and the fitted offsets. Pixels covered by fewer than three exposures are discarded. Because the line width is $\sim$1--1.5\,pix, the maps are slightly blurred along the dispersion direction, which differs by $10^\circ$ between the two visits, which is visible in Fig.~\ref{fig:sys1_spectrum}.

%% For this sample we use BibTeX plus aasjournalv7.bst to generate the

\bibliography{references}{}
\bibliographystyle{aasjournalv7}



\end{document}